%% file: main.tex
\documentclass[letterpaper,twocolumn,10pt]{article}
\PassOptionsToPackage{hyphens}{url}
\usepackage{usenix2019_v3}

\usepackage{graphicx}
\usepackage{booktabs}
\usepackage{amsmath}
\usepackage{xspace}
\usepackage{algorithm}
\usepackage[noend]{algpseudocode}
\usepackage{caption}
\hypersetup{
  pdftitle={Return of the Graph: Cost-Effective Large-k ANNS for Production Search and Recommendation},
  pdfauthor={Qiao Liang, Zhiguang Chen, Yue Yu, Nong Xiao}}

\newcommand{\sys}{RevANN\xspace}
\newcommand{\hm}{Helmsman\xspace}

\makeatletter
\def\@maketitle{\newpage
  \vbox{%
  \begin{center}%
    {\Large\bf \@title \par}%
    \vskip 1.5em
    {\large\it
     \lineskip .5em
     \begin{tabular}[t]{c}\@author
     \end{tabular}\par}%
  \end{center}%
  \vskip 1.5em
  }}
\makeatother

\begin{document}

\date{}

\title{\Large \bf Return of the Graph:\thanks{Our
  title continues the Star Wars allusion begun by \emph{The Clustering
  Strikes Back}~\cite{helmsman}. In the film saga, \emph{The Empire
  Strikes Back} (1980) is followed by \emph{Return of the Jedi} (1983).}\\Cost-Effective
  Large-$k$ ANNS for Production Search and Recommendation}

\author{
{\rm Qiao Liang$^{1,2}$, Zhiguang Chen$^{1}$, Yue Yu$^{2}$, Nong Xiao$^{1}$}\\[2pt]
$^{1}$Sun Yat-sen University\qquad $^{2}$Pengcheng Laboratory\\[2pt]
{\normalsize liangqao@mail2.sysu.edu.cn}
}

\maketitle

\input{sections/00_abstract}
\input{sections/01_introduction}
\input{sections/02_background}
\input{sections/03_design}
\input{sections/04_implementation}
\input{sections/05_evaluation}
\input{sections/06_limitations}
\input{sections/07_related}
\input{sections/08_conclusion}

\bibliographystyle{plain}
\bibliography{refs}

\end{document}

%% file: sections/00_abstract.tex

\begin{abstract}
Production search and recommendation return hundreds to thousands of
results for downstream reranking. Existing disk-based ANNS systems then spend most I/Os
fetching on-disk full-precision vectors of candidates already discovered,
which lowers throughput and raises latency. Under typical search and recommendation
settings, adjacency lists take most of a graph index's space. \sys
keeps vectors in DRAM and packs the adjacency lists of nearby vectors
into shared SSD pages. At 90\% recall it serves 4.8 to 10$\times$
the QPS per dollar of \hm and PipeANN, and matches in-memory HNSW's
(0.7 to 1.1$\times$) with 4 to 10$\times$ less DRAM.
\end{abstract}

%% file: sections/01_introduction.tex
\section{Introduction}\label{sec:intro}

Search and recommendation services retrieve candidates with
approximate nearest neighbor search (ANNS) before filtering and
reranking them, so the first stage returns hundreds to thousands of candidates
per query at about 90\% recall under millisecond
SLAs~\cite{helmsman,jddpsr,taobaoebr}. The corpora hold 0.1 to 10
billion embeddings of 64 to 128 int8 dimensions, and an in-memory
HNSW index over them spans terabytes and many
servers~\cite{helmsman}. Disk-based indexes, whether graph (DiskANN,
Starling, PipeANN) or clustering (SPANN, \hm), cut this DRAM by
keeping the full-precision vectors on the
SSD~\cite{diskann,starling,pipeann,spann,helmsman}. Their published
results stop at recall@10, and their cost at production $k$ is
unmeasured.

At production $k$ the I/Os of a disk-based index stop exploring and
start fetching. We trace PipeANN at $k{=}1{,}000$ on SIFT100M
(\S\ref{sec:motiv:reads}). After 200 I/Os the candidate pool already
holds 859 of the 1,000 true results, but each still costs one I/O to
fetch its vector for exact ranking, so draining the pool takes about
1,000 more, and PQ error adds several hundred I/Os that return
non-results. A query therefore needs at least $0.9k$ I/Os, \hm's
cluster reads grow with $k$ as well, and at $k{=}1{,}000$ both
saturate the SSD below 5,000 queries per second
(\S\ref{sec:eval:topk}).

We present \sys, a disk-based graph index that reverses the layout.
Full-precision vectors stay in DRAM and the SSD holds only adjacency
lists, packed by vector proximity. The reversal is affordable because at 64
to 128 int8 dimensions adjacency lists take 71 to 80\% of the index
and vectors 13 to 23\% (\S\ref{sec:motiv:space}). A 10B corpus needs
640\,GB, one server. Every candidate is scored exactly when it
appears in a fetched list, so I/Os follow the expansion of the walk,
tens of candidates instead of one result per I/O, and PQ error
disappears. Without vectors a page can hold more lists, and packing near vectors'
lists cuts I/Os a further 1.7 to 3.8$\times$ (\S\ref{sec:eval:topk}). The
reversal may look obvious. Yet to our knowledge, no
SSD-resident graph index has been designed around a DRAM-resident
full-precision vector set with the SSD read only for topology
(\S\ref{sec:related}).

On RedNote's production datasets released with \hm, SimRec (100M) and
SimSrch (0.5B), and on SIFT100M at recall 0.9, \sys reaches 5.0 to 41$\times$
PipeANN's peak throughput and 3.3 to 17$\times$ \hm's for $k$ from
100 to 10,000, with 4 to 44$\times$ fewer I/Os per query and 1.7 to
15$\times$ lower latency at the knee. Per dollar of a deployed server
it serves 4.8 to 10$\times$ the queries of \hm and 6.7 to
8.2$\times$ PipeANN's, matches in-memory HNSW's (0.7 to
1.1$\times$) with 4 to 10$\times$ less DRAM, and builds 20 to 41\%
faster than other on-disk indexes.

%% file: sections/02_background.tex
\section{Background and Motivation}\label{sec:bg}\label{sec:motiv}

\subsection{ANNS in the Wild}\label{sec:bg:workload}

\paragraph{Production $k$.}
In production search and recommendation, approximate nearest neighbor
search (ANNS) serves as the retrieval stage of a multi-stage
pipeline~\cite{youtube,fbebr,mobius,taobaoebr}. It returns hundreds to
thousands of candidates per query for downstream stages to filter and
rerank, with reported counts of 100--3,000 at RedNote~\cite{helmsman},
1,000 at JD.com~\cite{jddpsr}, and 9,600 at Taobao~\cite{taobaoebr}.
The recall target is around 90\%~\cite{helmsman}. Disk-based systems,
however, report their headline results at recall@1 to
recall@10~\cite{diskann,spann,starling,pipeann}, so their cost at
large $k$ is unvalidated.

\paragraph{Embeddings.}
In real-world search and recommendation systems, embeddings are typically 64- to
128-dimensional~\cite{jddpsr,ooddiskann,mobius,taobaoebr,nsg,helmsman},
and corpora range from millions to billions of vectors~\cite{youtube,nsg,jddpsr,mobius,spann,helmsman}. Serving indexes store one byte per
dimension via scalar quantization, as in Bing's SPACEV corpus,
Taobao's INT8 indexes, and the datasets released with
\hm~\cite{bigann21,spann,taobaoebr,helmsman} in RedNote. Quantizing to 8 bits is
essentially lossless, with proven error bounds~\cite{rabitq,erabitq}
and measured recall loss under 1\%~\cite{erabitq,lvq,qdrantsq}. It is
the default for vectors below 384 dimensions in
Elasticsearch~\cite{elasticsq} and recommended by Azure AI
Search~\cite{azuresq}.

Embedding models are retrained as often as daily, and each retraining
regenerates every vector. Deployments therefore rebuild indexes rather
than update them in place, up to ten thousand times per day at
RedNote~\cite{airbnb,taobaoebr,itemsage,manu,helmsman}.

\subsection{Disk-based ANNS}\label{sec:bg:disk}

A billion-scale HNSW index spans terabytes and many
servers~\cite{helmsman}. Disk-based systems move the index to the SSD
to cut this cost. The graph route (DiskANN~\cite{diskann}, Starling~\cite{starling},
PipeANN~\cite{pipeann}) guides the walk with in-memory product quantization (PQ)
codes~\cite{pq} and
stores each node's vector and adjacency list as one on-disk record,
so every expansion costs one I/O and every result one I/O. Starling
reorders the layout for locality and PipeANN overlaps computation with
in-flight I/Os. The clustering route (SPANN~\cite{spann},
\hm~\cite{helmsman}) keeps centroids in memory, replicates boundary
vectors across on-disk posting lists, and reads the nprobe nearest
lists in one batch, each in its entirety.

\subsection{Large $k$ Turns I/Os into Vector Fetches for Known Results}
\label{sec:motiv:reads}

\begin{figure}[t]
\centering
\includegraphics[width=\columnwidth]{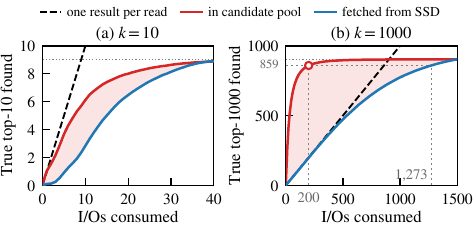}
\caption{Discovery and retrieval of the true top-$k$ along the walk.}
\label{fig:walktrace}
\end{figure}

At large $k$, most I/Os of a graph index fetch the on-disk
full-precision vectors of results already identified.
We show this by tracing
PipeANN at $k{=}10$ and $k{=}1000$ (Figure~\ref{fig:walktrace}) on SIFT100M (128$d$, uint8).
For each $k$ we take the smallest $L$ whose recall reaches 0.90. Traces are
averaged over the first 1,000 queries.

Figure~\ref{fig:walktrace} plots, for each $k$, how many true nearest
neighbors (NNs) have been found after a given number of I/Os. The red curve counts
the NNs currently in the candidate pool. The blue curve
counts the NNs whose full-precision vector has been fetched from the SSD.
The gray dotted line marks the 0.9$k$ target. The black dashed line marks one
result per I/O. It bounds the blue curve because each I/O targets one candidate.

A candidate is discovered as soon as an I/O returns an
adjacency list that contains it, so the
red curve can rise by tens per I/O. A candidate's I/O is issued only when no unread PQ-closer candidate
is in front of it, so the blue curve rises much more slowly.
The shaded area is this queue
of discovered NNs waiting for their I/O. The search stops only when every
entry in the pool has been read, where the two curves meet.

At $k{=}10$ the walk starts outside the neighborhood of the top-10
set, so the early I/Os approach the query and both curves rise
slowly. Most nodes read on the way are not NNs, so the blue curve
stays well below the one-per-I/O bound.

At $k{=}1000$ the top-$k$ set is a hundred times larger and the seeds already
fall inside its neighborhood. The threshold is loose, so almost every node the
walk reaches is a NN. The red curve rises steeply within the first tens of
I/Os, and the blue curve follows the one-per-I/O bound from the start.

\paragraph{Observation 1: at large $k$, most I/Os fetch vectors of NNs already discovered.}
NNs enter the pool early and are fetched late. In
Figure~\ref{fig:walktrace}(b), after 200 I/Os the candidate pool
already holds $859$ of the $1,000$ NNs and gains few more afterwards.
At that point only about $200$ vectors of these NNs have been fetched,
so more than $600$ discovered NNs are waiting for their I/O. Draining
this backlog takes about $1,000$ further I/Os, and the fetched
count reaches $859$ at I/O $1,273$. Therefore, I/Os that each fetch one
NN make up the majority of the walk. These I/Os discover little, since
PQ has already placed each of these NNs in the pool. They are issued
only because the final ranking needs the full-precision distance and
the vector lives on the SSD.

\paragraph{Observation 2: PQ error adds non-NN I/Os, and large $k$ multiplies them.}
After the candidate pool stops growing, the blue curve bends away from
the bound, which means a growing share of I/Os returns a non-NN. These
non-NNs sit in the pool because PQ ranks them ahead of NNs at
the boundary. Without their full-precision distance the search cannot
tell them apart from NNs. At $k{=}10$
the whole walk takes tens of I/Os, which caps this cost. At
$k{=}1000$ the horizontal gap between the blue curve and the bound
counts the I/Os that returned a non-NN, and by the end of the
walk it grows to several hundred, so PQ error becomes a large
absolute cost at large $k$.

\subsection{Adjacency Lists Dominate the Index}
\label{sec:motiv:space}

\begin{table}[b]
\centering
\footnotesize
\setlength{\tabcolsep}{3.5pt}
\caption{Size of the three components.}
\label{tab:components}
\begin{tabular}{@{}lrrrrr@{}}
\toprule
Dataset & $n$ & $d$ & Vectors (GB) & Adjacency (GB) & PQ (GB) \\
\midrule
SimRec & 100M & 64 & 6.4 (13\%) & 38.8 (80\%) & 3.2 (7\%) \\
SimSrch & 0.5B & 64 & 32.0 (13\%) & 194.0 (80\%) & 16.0 (7\%) \\
SIFT100M & 100M & 128 & 12.8 (23\%) & 38.8 (71\%) & 3.2 (6\%) \\
\bottomrule
\end{tabular}
\end{table}

A graph index stores three components per node. For the 64--128
dimensional int8 embeddings of \S\ref{sec:bg:workload}, the vector
takes 64--128 bytes, the adjacency list 388 bytes ($R{=}96$ 4-byte
neighbor IDs plus a count), and the PQ code 32 bytes. In the PipeANN
indexes of \S\ref{sec:motiv:reads} and \S\ref{sec:eval}
(Table~\ref{tab:components}), adjacency lists thus take 71--80\% of
the index, vectors 13--23\%, and PQ codes 6--7\%.

%% file: sections/03_design.tex
\section{Design}\label{sec:design}

\subsection{Overview}

\sys's central decision follows from \S\ref{sec:motiv}. Since most
I/Os at large $k$ fetch the on-disk vectors of results already
identified, \sys reverses the layout. With the vectors in DRAM, an
I/O fetches only adjacency lists, every candidate is exactly scored
on discovery, and I/Os scale with the expansion of the walk ($R$ new
candidates per I/O) rather than with $k$. The adjacency lists take
71--80\% of the index, so leaving them on the SSD preserves most of
the DRAM saving.

\subsection{Storage Layout}\label{sec:design:layout}

\paragraph{Feasibility.}
The vectors of the 0.5B production corpus SimSrch need 32\,GB of
DRAM. RedNote's largest corpus, at 10B vectors, needs 640\,GB and
fits in one server, while its in-DRAM HNSW deployment spans ten
shards and 2.5\,TB~\cite{helmsman}.

\paragraph{Layout.}
DRAM holds the vectors, an ID-page mapping, and a navigation graph.
The ID-page mapping locates the adjacency lists on the
SSD. On SimRec (100M, 64$d$) the three take 6.4, 0.8, and
0.27\,GB.
Adjacency lists are placed in the order of a \textbf{two-level $k$-means} over the
vectors. A page thus holds nodes that are close in the vector space, and a query that
needs one of them likely needs the others.

\paragraph{What an I/O returns.}
One I/O returns a page of adjacency lists, 10 at $R{=}96$. Every ID is
scored exactly from DRAM on arrival, which removes the on-disk vector
fetches. A candidate whose page has already been read is never read
again. No PQ code is involved, so the search never reads the
non-members that PQ error admits (Observation 2,
\S\ref{sec:motiv:reads}). I/Os
thus follow the walk rather than $k$. On SimRec at $k{=}1000$ and
90\% recall, PipeANN needs 1,077 I/Os per query. The same graph with
the vectors in DRAM and the id-order layout needs 291, and
packing ten near lists brings this to 88 (\S\ref{sec:eval:topk}).

\subsection{Search Path}\label{sec:design:search}

Algorithm~\ref{alg:search} gives the search path of one query. The
pool $P$ holds the $L$ nearest candidates found so far, and the seen
set $S$ records every node scored with its exact distance. A query
starts from the 32 nearest nodes of the 1\% sampled in-memory
navigation graph, keeps up to $W$ page reads in flight for the
nearest unvisited candidates of $P$, scores every ID on each page
from the DRAM vectors, and returns the $k$ nearest nodes of $S$ once
$P$ has no unvisited candidate. Since the answer comes from $S$
rather than $P$, $L$ is set by the recall target alone and can be far
below $k$. At $k{=}3000$ on SIFT100M, $L{=}154$ reaches 90\% recall.

\begin{algorithm}[t]
\caption{Search path of one query}\label{alg:search}
\begin{algorithmic}[1]
\Require query $q$, result size $k$, pool size $L$, beam width $W$
\State $P \gets$ 32 nearest nodes of $q$ in the navigation graph
\State $S \gets P$ \Comment{seen set}
\While{$P$ has an unvisited node \textbf{or} an I/O is in flight}
  \While{in flight $< W$ \textbf{and} $P$ has unvisited nodes}
    \State $u \gets$ nearest unvisited node in $P$, mark $u$ visited
    \State issue a read for the page of $u$
  \EndWhile
  \State wait until one page lands
  \For{each node $v$ in the page}
    \State score $v$ from DRAM and add it to $S$ if not seen
    \State score the neighbors of $v$ from DRAM, add them to $S$ and to $P$
  \EndFor
  \State keep the $L$ nearest nodes in $P$
\EndWhile
\State \Return the $k$ nearest nodes in $S$
\end{algorithmic}
\end{algorithm}

%% file: sections/04_implementation.tex
\section{Implementation}\label{sec:impl}

\sys consists of an offline index builder and a search engine,
about 4,000 lines of C++ in total. From PipeANN~\cite{pipeann} we
take only the SPDK~\cite{spdk} user-space NVMe I/O path and the int8
distance routines. The builder reads the raw int8 vectors and
produces the index components of \S\ref{sec:design:layout}. It
constructs the Vamana
graph~\cite{diskann} with the PipeANN builder's algorithm and
parameters, with the greedy-search inner loop and the output stage
rewritten, and then packs the lists into pages in the order of the
two-level $k$-means of \S\ref{sec:design:layout}. The resulting
graph reaches recall at $k{=}1000$ within 0.03\% of the
PipeANN-built graph (\S\ref{sec:eval:build}) and cost 28--41\% less
construction time than PipeANN and 20--36\% less than \hm.
During the search each thread
owns one NVMe queue pair and preallocates its $W$ DMA page buffers,
pool, seen set, and visited bitmap, so the query path allocates no
memory.

%% file: sections/05_evaluation.tex
\section{Evaluation}\label{sec:eval}

Our evaluation answers four questions. At 90\% recall, how do each
system's throughput, latency, and I/Os scale as $k$ grows from 10 to
10,000 (\S\ref{sec:eval:topk})? How does the gap develop as load rises from a
single client to saturation (\S\ref{sec:eval:ramp})? What does each
system cost in DRAM and dollars, and how much of \hm's memory
footprint is inherent to its design (\S\ref{sec:eval:cost})? What does
each index cost to build (\S\ref{sec:eval:build})?

\subsection{Setup}\label{sec:eval:setup}

\paragraph{Hardware.}
Every experiment runs on one server with two AMD EPYC 9754 CPUs
(256 cores, AVX-512, two NUMA nodes), 1.5\,TB of DDR5-4800, one
Huawei eKitStor Xtreme 116P SSD (30.72\,TB, PCIe 5.0 ${\times}4$),
and Ubuntu 24.04 with Linux 6.8.

\paragraph{Datasets.}
SimRec (100M vectors, 64$d$ int8, recommendation) and SimSrch (0.5B,
64$d$ int8, search) are the two production-distribution datasets in RedNote
released with \hm~\cite{helmsman}. Their production workloads
request $k$ from 100 to 1,000 and from 100 to 3,000, respectively (Table 2
of~\cite{helmsman}). SIFT100M (128$d$, uint8) adds a
higher-dimensional corpus. SimSrch contains
35,325 identical vectors that drive some \hm and HNSW queries to
zero recall, so we deduplicate them for those two systems, which
raises \hm's SimSrch throughput by up to 12$\times$ at small $k$.
\sys and PipeANN are unaffected.

\paragraph{Baselines and Parameters.}
\sys runs Algorithm~\ref{alg:search} with $W{=}8$. PipeANN~\cite{pipeann}
runs with beam 32, 32-byte PQ, and the same $R{=}96$ graphs.
We reuse its 1\% sampled in-memory navigation graph. \hm is the released
implementation. We raise its serving worker count from 32 to 128 so
that threads beyond 32 add concurrency rather than queueing, and
lift its \texttt{nprobe} cap, SPDK queue depth, and read buffers where $k \ge
3{,}000$ needs more reads per query than the released configuration
allows. The in-memory reference is
hnswlib~\cite{hnsw} with $M{=}24$ and
efConstruction 120. We do not run Starling~\cite{starling}, whose
graph-aware page layout and page search trail both PipeANN and \hm in
their evaluations~\cite{pipeann,helmsman}.

\subsection{Scaling with Top-$k$}\label{sec:eval:topk}

\begin{figure}[t]
\centering
\includegraphics[width=\columnwidth]{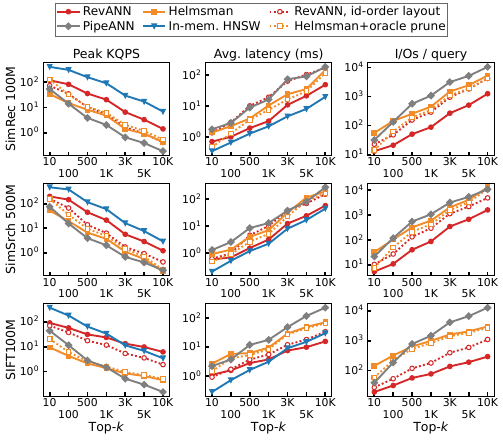}
\caption{Throughput, latency, and I/Os at recall 0.9.}
\label{fig:topk}
\end{figure}

\paragraph{Method.}
We sweep $k$ from 10 to 10,000, past both production ranges, on
every dataset. For each (system,
dataset, $k$) we calibrate the single accuracy
parameter ($L$ for \sys and PipeANN, \textit{nprobe} for \hm, $ef$
for HNSW) to the smallest value that reaches recall 0.90, then ramp
threads until throughput saturates. We report the peak throughput,
the I/Os per query at the peak, and the mean latency at the knee,
the smallest thread count that reaches 90\% of the peak. We use 20,000 queries
per run and 200,000 for runs under two seconds. The released \hm
has no adaptive pruning (LLSP), so we add an oracle prune. For every
query we pick the \textit{nprobe} that minimizes the clusters read at recall
0.90 (dotted line). We also run \sys on the default id-order layout (open
red markers) to isolate the contribution of adjacency list placement.

\paragraph{Results.}
Figure~\ref{fig:topk} reports the results. For $k \ge 100$, \sys's
peak throughput is 5.9--10.1$\times$ PipeANN's on SimRec,
6.3--11.5$\times$ on SimSrch, and 5.0--41$\times$ on SIFT100M, and
3.3--5.6$\times$, 5.1--7.6$\times$, and 13--17$\times$ \hm's.

The I/O column explains the throughput. At saturation every
SSD-resident system drives the device at 1.4--2.3M I/Os per
second. \sys issues 6--44$\times$ fewer I/Os than PipeANN and
4--13$\times$ fewer than \hm. PipeANN's I/Os grow linearly with $k$ (134 to 10,535 on
SimRec from $k{=}100$ to $10{,}000$) because each result costs one
I/O (Observation 1, \S\ref{sec:motiv:reads}). \hm's I/Os follow the calibrated
\textit{nprobe} (144 to 5,304 clusters on SimRec, 104 to 13,256 on
SimSrch). \sys's I/Os follow the walk
(21 to 1,252 on SimRec, 32 to 294 on SIFT100M).
Oracle pruning cuts \hm's I/Os by 1.5--2.3$\times$ at $k{=}100$ and by
at most 1.5$\times$ at $k \ge 500$, but still leaves them 3.4--11$\times$
above \sys's at $k \ge 500$.

The id-order layout separates the two sources of this saving. It
keeps the vectors in DRAM but leaves unrelated lists on a page, so
its gap to PipeANN measures the vectors in DRAM and its gap to \sys
measures the placement. Against PipeANN it issues 2.2--12$\times$
fewer I/Os and serves 2.2--13$\times$ the peak throughput because
no result costs an I/O and $L$ stays below $k$. Packing near lists
on a page then cuts the
I/Os a further 1.7--3.8$\times$ and lifts the peak throughput
1.5--4.1$\times$.

Latency follows the same order. At the knee, \sys is 2.4--15$\times$
below PipeANN and 1.7--5.0$\times$ below \hm. Against in-memory HNSW,
\sys is 1.3--2.2$\times$ slower at $k{=}100$ but is faster on
SIFT100M from $k{=}3{,}000$ on (7.5 against 9.1\,ms at $k{=}3{,}000$,
15.6 against 29.8\,ms at $k{=}10{,}000$), where its peak throughput is
also 17--80\% higher. In hnswlib the search must
keep and expand $ef \ge k$ candidates to return the answers directly
from the candidate list, and on SIFT100M $ef{=}k$ already gives recall
0.98.

\subsection{Throughput and Latency under Load}\label{sec:eval:ramp}

\begin{figure}[t]
\centering
\includegraphics[width=\columnwidth]{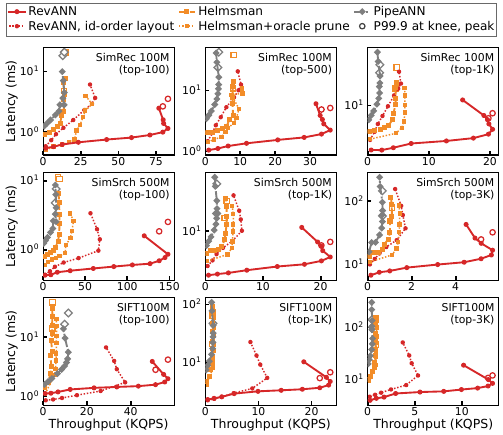}
\caption{Throughput against latency under a thread ramp at recall 0.9.}
\label{fig:ramp}
\end{figure}

Each panel fixes the dataset and $k$, keeps the parameter calibrated
in \S\ref{sec:eval:topk}, and adds threads until past
the saturation point. The curves give the mean latency. Dotted curves
give the two variants of \S\ref{sec:eval:topk}, \sys on the id-order
layout and \hm with the oracle prune. Open markers
give the P99.9 latency at the knee and at the peak, each measured in
one session of 200,000 queries run three times, with the first pass
discarded.
Figure~\ref{fig:ramp} reports the results. \sys's curves stay flat
until saturation. \hm and PipeANN
turn upward within the first few thread counts and saturate at
3--16$\times$ and 3--6$\times$ their single-thread latency
(17--46\,ms and 24--32\,ms at $k{=}1{,}000$, 58--113\,ms and
61--71\,ms at $k{=}3{,}000$). The gap in both throughput and
latency at saturation widens with $k$.

The late saturation follows from the I/Os per query. Latency
rises slowly until the device queue fills. Each \sys
thread keeps $W{=}8$ I/Os in flight, so the device reaches its IOPS
limit at 80--128 threads. At that point
$\text{query rate} = \text{IOPS} / \text{I/Os per query}$ and
$\text{mean latency} = \text{in-flight queries} / \text{query rate}$. A
system that reads 12$\times$ fewer pages per query therefore
saturates at 12$\times$ the throughput, and at the same thread count
its latency is 12$\times$ lower. A \hm thread instead submits all
nprobe I/Os of a query at once, so 32 threads already keep over
10,000 I/Os outstanding and saturate the device, and the climb to
its peak at 64--128 threads adds queueing rather than device
parallelism. The tail follows the same pattern. At $k{=}1{,}000$
\sys's P99.9 latency is 5.4--6.0\,ms at the knee and 6.6--7.4\,ms at
the peak, against 16--21 and 31--65\,ms for \hm and 20--47 and
47--61\,ms for PipeANN, whose threads keep all nprobe I/Os of a
query and a beam of 32 in flight, respectively.

\subsection{Memory and Cost}\label{sec:eval:cost}

\begin{table}[t]
\centering
\footnotesize
\setlength{\tabcolsep}{3pt}
\caption{Memory and cost at the saturation point, $k{=}1{,}000$.}
\label{tab:cost}
\begin{tabular}{@{}lrrrrrr@{}}
\toprule
 & $T$ & DRAM & SSD & Cost & Peak & QPS/\$ \\
 & & (GB) & (GB) & (\$) & (KQPS) & \\
\midrule
\multicolumn{7}{@{}l}{\emph{SimRec 100M}} \\
HNSW & 256 & 78.7 & -- & 630 & 91.0 & 144 \\
\quad no visited lists & 256 & 27.5 & -- & 220 & 91.0 & 413 \\
PipeANN & 64 & 4.6 & 46 & 46 & 2.0 & 44 \\
\hm & 128 & 9.6 & 33 & 83 & 4.7 & 57 \\
\quad tables removed & 128 & 3.4 & 35 & 34 & 4.5 & 129 \\
\sys & 80 & 8.1 & 41 & 73 & 20.4 & 280 \\
\midrule
\multicolumn{7}{@{}l}{\emph{SimSrch 500M}} \\
HNSW & 256 & 399.2 & -- & 3194 & 60.6 & 19 \\
\quad no visited lists & 256 & 143.2 & -- & 1146 & 60.6 & 53 \\
PipeANN & 48 & 21.9 & 228 & 221 & 2.0 & 9.1 \\
\hm & 64 & 44.8 & 164 & 392 & 3.7 & 9.4 \\
\quad tables removed & 64 & 14.1 & 175 & 148 & 3.5 & 24 \\
\sys & 80 & 38.2 & 205 & 347 & 21.7 & 62 \\
\midrule
\multicolumn{7}{@{}l}{\emph{SIFT100M}} \\
HNSW & 128 & 59.7 & -- & 478 & 33.6 & 70 \\
\quad no visited lists & 128 & 34.1 & -- & 273 & 33.6 & 123 \\
PipeANN & 48 & 4.6 & 59 & 48 & 1.5 & 31 \\
\hm & 64 & 9.3 & 66 & 88 & 1.4 & 16 \\
\quad tables removed & 64 & 3.2 & 68 & 39 & 1.3 & 33 \\
\sys & 112 & 14.8 & 41 & 127 & 23.5 & 186 \\
\bottomrule
\end{tabular}
\end{table}

\begin{table}[t]
\centering
\footnotesize
\setlength{\tabcolsep}{4pt}
\caption{DRAM breakdown on SimSrch 500M, in GB.}
\label{tab:dram}
\begin{tabular}{@{}lrrrr@{}}
\toprule
 & HNSW & PipeANN & \hm & \sys \\
\midrule
Vectors or PQ codes & 32.0 & 16.0 & -- & 32.0 \\
Graph or centroid index & 104.2 & 1.4 & 9.0 & 1.4 \\
ID mapping & 4.0 & 4.0 & 20.5 & 4.0 \\
Norm table & -- & -- & 10.2 & -- \\
Per-thread state & 256.0 & 0.5 & 5.1 & 0.8 \\
Other & 3.0 & -- & -- & -- \\
\midrule
Total & 399.2 & 21.9 & 44.8 & 38.2 \\
\bottomrule
\end{tabular}
\end{table}

\paragraph{Footprint.}
Table~\ref{tab:cost} reports each system at its peak-throughput
thread count $T$. We record each run's resident set size and subtract the benchmark's own working
set for every system (0.1--1.3\,GB) and hnswlib's insert-time
structures (8.3--41.5\,GB for HNSW and 0.7--3.3\,GB for \hm's
centroid index). We price DRAM at 8\,\$/GB and SSD at 0.2\,\$/GB
following~\cite{helmsman, samsung-ddr5, samsung-pm9d3a}. Prices have
since risen, by about 3.6$\times$ for server DRAM and 2.6$\times$ for
enterprise SSDs from 4Q25 to 3Q26~\cite{trendforce-1q26, trendforce-3q26}.
Since DRAM dominates the cost of every system but PipeANN, the rise
moves the per-dollar ratios below by less than 5\%, and those of the
deployed estimate by at most 15\%.

\paragraph{Storage cost efficiency.}
\sys balances throughput against footprint. Per dollar of DRAM and
SSD it serves 1.9--3.3$\times$ the queries of hnswlib, 4.9--12$\times$
\hm, and 6.1--6.8$\times$ PipeANN. hnswlib delivers 1.4--4.5$\times$
the throughput but holds 4--10$\times$ the DRAM, and all of it grows
with the corpus. With its visited lists removed, HNSW still holds
2.3--3.7$\times$ \sys's DRAM, and \sys serves 0.7--1.5$\times$ its
queries per dollar. PipeANN costs 1.6--2.6$\times$ less than \sys
but serves 10--16$\times$ fewer queries.

\paragraph{Deployed cost.}
We also price each row as a deployed instance on the testbed server,
which matches \hm's production servers with 12 NVMe SSDs and
0.7--1.1\,TB DRAM~\cite{helmsman}. The instance takes $T$ cores at
93\,\$ each (EPYC 9754 list price~\cite{phoronix-9754}), DRAM at
8\,\$/GB, one whole 3.84\,TB SSD at 768\,\$ for the SSD-resident
systems, whose peaks saturate the device (\S\ref{sec:eval:topk}),
and a core share of the chassis, NIC, and three years of power and
cooling, about 9,000\,\$ per
server~\cite{supermicro-2025hs,nvidia-cx7}. Cores and shared parts
take 87--99\% of this cost, so queries per dollar follow queries per
core. \sys serves 210--271 per core, PipeANN and \hm 22--58, and
hnswlib 237--356, which like \sys scores every seen candidate
exactly. \sys's queries per dollar are therefore 6.7--8.2$\times$
PipeANN's, 4.8--10$\times$ \hm's, and 0.7--1.1$\times$ hnswlib's, so
its saving over in-memory HNSW is the 4--10$\times$ DRAM at matched
throughput per core.

\paragraph{HNSW's visited lists.}
hnswlib allocates a flat visited list of 2 bytes per vector for each
concurrent search, 25.6--256\,GB at the peak $T$ (per-thread state row of
Table~\ref{tab:dram}), which belongs to the
library rather than the index. The row \emph{no visited lists}
deducts it at unchanged throughput.

\paragraph{\hm's tables.}
The \hm paper reports only an 8\,GB memory footprint on RedSrch0.5B,
the production counterpart of SimSrch~\cite{helmsman}. We measure
44.8\,GB (Table~\ref{tab:dram}). Its centroid index and cluster-page
mapping take 9.0\,GB.
The other 30.7\,GB is the ID-cluster mapping
(8 bytes, vector to result ID) and the norm table (4 bytes,
$\|x\|^2$ for distances from inner products). Since \hm
replicates each vector into about five clusters, the two tables hold
2.5 billion entries, as large as \sys's entire vector array.

We removed both tables by storing the IDs in the on-disk record and
computing each norm from the cluster payload. This saves 64--69\% of
\hm's DRAM at the cost of more cluster reads per query and one extra
norm computation per distance, which lowers throughput by 6\%. It
cuts \hm's price by 2.3--2.6$\times$, but its throughput
stays 4.6--18$\times$ below \sys's and its QPS per dollar
2.2--5.6$\times$ below.

\subsection{Index Build Time}\label{sec:eval:build}

\begin{figure}[t]
\centering
\includegraphics[width=\columnwidth]{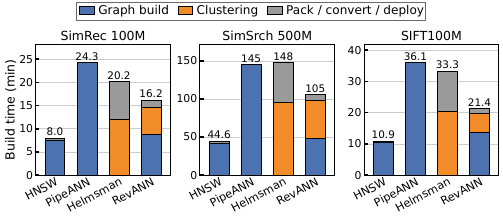}
\caption{Index build time.}
\label{fig:build}
\end{figure}

Figure~\ref{fig:build} reports index build time, with the graph
builders and hnswlib on 96 threads, \hm's $k$-means on one AMD MI210
GPU, and \hm's remaining steps on its released tools, whose thread
counts are fixed in the code and reach 512. \sys
builds in 16--105 minutes, 28--41\% less than PipeANN and 20--36\%
less than \hm.

%% file: sections/06_limitations.tex
\section{Limitations and Discussion}\label{sec:limitations}
\sys assumes the vector is smaller than its adjacency list, which
holds up to about 384 dimensions at int8, 192 at fp16, and 96 at
fp32. Beyond that the vector array outgrows DRAM, and the opposite
allocation of DGAI and GPS applies (\S\ref{sec:related}).

\paragraph{Beyond one SSD.}
More SSDs raise the I/O rate but not the CPU work per query. To
measure that limit we put the indexes in DRAM with a 35\,$\mu$s completion delay in place
of each SSD read, which removes the IOPS cap but keeps the device
latency. At $k{=}1{,}000$ \sys's peak rises to 0.6--0.83$\times$
the throughput of HNSW. PipeANN peaks at
0.41--0.50$\times$ \sys's limit. Our lead shrinks here because
once the I/O latency is covered by
computation, PipeANN does 80--90\% less CPU work per read than \sys,
one node and its PQ distances against ten adjacency lists scored
exactly, but still issues 12--19$\times$ more reads.
\hm scores all vectors and ranks them in one
pass, which costs about twice \sys's CPU time per query, so
it peaks at 0.30--0.58$\times$ \sys's limit.

%% file: sections/07_related.tex
\section{Related Work}\label{sec:related}

A recent line of work within disk-based graph indexes treats
adjacency lists and vectors as separate objects. DGAI~\cite{dgai}
stores topology and vectors as two on-disk files, so index updates
rewrite topology without touching vectors. GPS~\cite{gps}
keeps the coupled on-disk page but devotes its memory cache to
adjacency lists rather than vectors, and packs the adjacency lists of
a node's neighbors into its page. In both, the full-precision vectors
stay on the SSD. \sys inverts this allocation, because for
low-dimensional int8 embeddings the vector is the smaller component
(\S\ref{sec:motiv:space}). BBC~\cite{bbc} targets large $k$ on
in-memory quantization-based indexes, where the cost is the result
collector and the re-ranking step rather than I/O.

%% file: sections/08_conclusion.tex
\section{Conclusion}\label{sec:conclusion}

At the large $k$ of production search and recommendation, most I/Os
of existing disk-based indexes fetch vectors of results already found, while
adjacency lists dominate the index. \sys therefore keeps the vectors
in DRAM and reads the SSD only for adjacency lists, packed by vector
proximity. At 90\% recall it serves 4.8 to 10$\times$ the QPS per
dollar of \hm and PipeANN, and in-memory HNSW's with 4 to
10$\times$ less DRAM.

%% file: refs.bib
@inproceedings {helmsman,
author = {Yuchen Huang and Baiteng Ma and Yiping Sun and Yang Shi and Xiao Chen and Xiaocheng Zhong and Zhiyong Wang and Yao Hu and Erci Xu and Chuliang Weng},
title = {The Clustering Strikes Back: Building {Cost-Effective} and {High-Performance} {ANNS} at Scale with {Helmsman} (Operational Systems)},
booktitle = {20th USENIX Symposium on Operating Systems Design and Implementation (OSDI 26)},
year = {2026},
isbn = {978-1-939133-55-7},
address = {Seattle, WA},
pages = {1623--1639},
url = {https://www.usenix.org/conference/osdi26/presentation/huang-yuchen},
publisher = {USENIX Association},
month = jul
}

@inproceedings{diskann,
 author = {Jayaram Subramanya, Suhas and Devvrit, Fnu and Simhadri, Harsha Vardhan and Krishnawamy, Ravishankar and Kadekodi, Rohan},
 booktitle = {Advances in Neural Information Processing Systems},
 publisher = {Curran Associates, Inc.},
 title = {{DiskANN}: Fast Accurate Billion-point Nearest Neighbor Search on a Single Node},
 url = {https://proceedings.neurips.cc/paper_files/paper/2019/file/09853c7fb1d3f8ee67a61b6bf4a7f8e6-Paper.pdf},
 volume = {32},
 year = {2019}
}

@article{starling,
author = {Wang, Mengzhao and Xu, Weizhi and Yi, Xiaomeng and Wu, Songlin and Peng, Zhangyang and Ke, Xiangyu and Gao, Yunjun and Xu, Xiaoliang and Guo, Rentong and Xie, Charles},
title = {{Starling}: An {I/O-Efficient} Disk-Resident Graph Index Framework for High-Dimensional Vector Similarity Search on Data Segment},
year = {2024},
publisher = {Association for Computing Machinery},
address = {New York, NY, USA},
volume = {2},
number = {1},
url = {https://doi.org/10.1145/3639269},
doi = {10.1145/3639269},
journal = {Proc. ACM Manag. Data},
month = mar,
articleno = {14},
numpages = {27},
}

@inproceedings {pipeann,
  author = {Hao Guo and Youyou Lu},
  title = {Achieving {Low-Latency} {Graph-Based} Vector Search via Aligning {Best-First} Search Algorithm with {SSD}},
  booktitle = {19th USENIX Symposium on Operating Systems Design and Implementation (OSDI 25)},
  year = {2025},
  isbn = {978-1-939133-47-2},
  address = {Boston, MA},
  pages = {171--186},
  url = {https://www.usenix.org/conference/osdi25/presentation/guo},
  publisher = {USENIX Association},
  month = jul
}

@inproceedings{spann,
author = {Chen, Qi and Zhao, Bing and Wang, Haidong and Li, Mingqin and Liu, Chuanjie and Li, Zengzhong and Yang, Mao and Wang, Jingdong},
title = {{SPANN}: highly-efficient billion-scale approximate nearest neighbor search},
year = {2021},
isbn = {9781713845393},
publisher = {Curran Associates Inc.},
address = {Red Hook, NY, USA},
booktitle = {Proceedings of the 35th International Conference on Neural Information Processing Systems},
articleno = {398},
numpages = {14},
series = {NIPS '21}
}

@misc{dgai,
      title={{DGAI}: Decoupled On-Disk Graph-Based {ANN} Index for Efficient Updates and Queries},
      author={Jiahao Lou and Shufeng Gong and Quan Yu and Hao Guo and Youyou Lu and Song Yu and Yanfeng Zhang and Tiezheng Nie and Ge Yu},
      year={2026},
      howpublished={arXiv:2510.25401},
      primaryClass={cs.DB},
      url={https://arxiv.org/abs/2510.25401},
}

@article{gps,
author = {Yin, Peiqi and Yan, Xiao and Zhou, Qihui and Li, Hui and Li, Xiaolu and Wang, Meiling and Zhang, Lin and Yao, Xin and Cheng, James},
title = {{GPS}: Revisiting the Data Layout for Disk-based High-Dimensional Vector Search},
year = {2026},
publisher = {Association for Computing Machinery},
address = {New York, NY, USA},
volume = {4},
number = {3},
url = {https://doi.org/10.1145/3802069},
doi = {10.1145/3802069},
journal = {Proc. ACM Manag. Data},
month = may,
articleno = {192},
numpages = {29},
}

@misc{bbc,
  author       = {Yin, Ziqi and Cong, Gao and Zeng, Kai and Zhu, Jinwei and
                  Cui, Bin},
  title        = {{BBC}: Improving Large-$k$ Approximate Nearest Neighbor
                  Search with a Bucket-based Result Collector},
  howpublished = {arXiv:2604.01960},
  year         = {2026}
}

@ARTICLE{hnsw,
  author={Malkov, Yu A. and Yashunin, D. A.},
  journal={IEEE Transactions on Pattern Analysis and Machine Intelligence},
  title={Efficient and Robust Approximate Nearest Neighbor Search Using Hierarchical Navigable Small World Graphs},
  year={2020},
  volume={42},
  number={4},
  pages={824-836},
  doi={10.1109/TPAMI.2018.2889473}}

@ARTICLE{pq,
  author={Jégou, Herve and Douze, Matthijs and Schmid, Cordelia},
  journal={IEEE Transactions on Pattern Analysis and Machine Intelligence},
  title={Product Quantization for Nearest Neighbor Search},
  year={2011},
  volume={33},
  number={1},
  pages={117-128},
  doi={10.1109/TPAMI.2010.57}}

@article{rabitq,
author = {Gao, Jianyang and Long, Cheng},
title = {{RaBitQ}: Quantizing High-Dimensional Vectors with a Theoretical Error Bound for Approximate Nearest Neighbor Search},
year = {2024},
publisher = {Association for Computing Machinery},
address = {New York, NY, USA},
volume = {2},
number = {3},
url = {https://doi.org/10.1145/3654970},
doi = {10.1145/3654970},
journal = {Proc. ACM Manag. Data},
month = may,
articleno = {167},
numpages = {27},
}

@article{erabitq,
author = {Gao, Jianyang and Gou, Yutong and Xu, Yuexuan and Yang, Yongyi and Long, Cheng and Wong, Raymond Chi-Wing},
title = {Practical and Asymptotically Optimal Quantization of High-Dimensional Vectors in {Euclidean} Space for Approximate Nearest Neighbor Search},
year = {2025},
publisher = {Association for Computing Machinery},
address = {New York, NY, USA},
volume = {3},
number = {3},
url = {https://doi.org/10.1145/3725413},
doi = {10.1145/3725413},
journal = {Proc. ACM Manag. Data},
month = jun,
articleno = {202},
numpages = {26},
}

@article{lvq,
author = {Aguerrebere, Cecilia and Bhati, Ishwar Singh and Hildebrand, Mark and Tepper, Mariano and Willke, Theodore},
title = {Similarity Search in the Blink of an Eye with Compressed Indices},
year = {2023},
publisher = {VLDB Endowment},
volume = {16},
number = {11},
issn = {2150-8097},
url = {https://doi.org/10.14778/3611479.3611537},
doi = {10.14778/3611479.3611537},
journal = {Proc. VLDB Endow.},
month = jul,
pages = {3433–3446},
numpages = {14}
}

@misc{qdrantsq,
  key          = {Qdrant},
  title        = {{Qdrant} Documentation: Quantization},
  howpublished = {\url{https://qdrant.tech/documentation/guides/quantization/}},
  note         = {Accessed 2026-09}
}

@misc{elasticsq,
  key          = {Elastic},
  title        = {{Elasticsearch} Reference: Dense Vector Field Type},
  howpublished = {\url{https://www.elastic.co/docs/reference/elasticsearch/mapping-reference/dense-vector}},
  note         = {Accessed 2026-09}
}

@misc{azuresq,
  key          = {Azure},
  title        = {{Azure} {AI} Search: Compress Vectors Using Scalar or
                  Binary Quantization},
  howpublished = {\url{https://learn.microsoft.com/en-us/azure/search/vector-search-how-to-quantization}},
  note         = {Accessed 2026-09}
}

@misc{spdk,
  key          = {SPDK},
  title        = {{SPDK}: Storage Performance Development Kit},
  howpublished = {\url{https://spdk.io/}},
  note         = {Accessed 2026-09}
}

@inproceedings{youtube,
author = {Covington, Paul and Adams, Jay and Sargin, Emre},
title = {Deep Neural Networks for {YouTube} Recommendations},
year = {2016},
isbn = {9781450340359},
publisher = {Association for Computing Machinery},
address = {New York, NY, USA},
url = {https://doi.org/10.1145/2959100.2959190},
doi = {10.1145/2959100.2959190},
booktitle = {Proceedings of the 10th ACM Conference on Recommender Systems},
pages = {191–198},
numpages = {8},
location = {Boston, Massachusetts, USA},
series = {RecSys '16}
}

@inproceedings{fbebr,
author = {Huang, Jui-Ting and Sharma, Ashish and Sun, Shuying and Xia, Li and Zhang, David and Pronin, Philip and Padmanabhan, Janani and Ottaviano, Giuseppe and Yang, Linjun},
title = {Embedding-based Retrieval in {Facebook} Search},
year = {2020},
isbn = {9781450379984},
publisher = {Association for Computing Machinery},
address = {New York, NY, USA},
url = {https://doi.org/10.1145/3394486.3403305},
doi = {10.1145/3394486.3403305},
booktitle = {Proceedings of the 26th ACM SIGKDD International Conference on Knowledge Discovery \& Data Mining},
pages = {2553–2561},
numpages = {9},
location = {Virtual Event, CA, USA},
series = {KDD '20}
}

@inproceedings{taobaoebr,
author = {Li, Sen and Lv, Fuyu and Jin, Taiwei and Lin, Guli and Yang, Keping and Zeng, Xiaoyi and Wu, Xiao-Ming and Ma, Qianli},
title = {Embedding-based Product Retrieval in {Taobao} Search},
year = {2021},
isbn = {9781450383325},
publisher = {Association for Computing Machinery},
address = {New York, NY, USA},
url = {https://doi.org/10.1145/3447548.3467101},
doi = {10.1145/3447548.3467101},
booktitle = {Proceedings of the 27th ACM SIGKDD Conference on Knowledge Discovery \& Data Mining},
pages = {3181–3189},
numpages = {9},
location = {Virtual Event, Singapore},
series = {KDD '21}
}

@inproceedings{jddpsr,
author = {Zhang, Han and Wang, Songlin and Zhang, Kang and Tang, Zhiling and Jiang, Yunjiang and Xiao, Yun and Yan, Weipeng and Yang, Wen-Yun},
title = {Towards Personalized and Semantic Retrieval: An End-to-End Solution for E-commerce Search via Embedding Learning},
year = {2020},
isbn = {9781450380164},
publisher = {Association for Computing Machinery},
address = {New York, NY, USA},
url = {https://doi.org/10.1145/3397271.3401446},
doi = {10.1145/3397271.3401446},
booktitle = {Proceedings of the 43rd International ACM SIGIR Conference on Research and Development in Information Retrieval},
pages = {2407–2416},
numpages = {10},
location = {Virtual Event, China},
series = {SIGIR '20}
}

@inproceedings{mobius,
author = {Fan, Miao and Guo, Jiacheng and Zhu, Shuai and Miao, Shuo and Sun, Mingming and Li, Ping},
title = {{MOBIUS}: Towards the Next Generation of Query-Ad Matching in {Baidu}'s Sponsored Search},
year = {2019},
isbn = {9781450362016},
publisher = {Association for Computing Machinery},
address = {New York, NY, USA},
url = {https://doi.org/10.1145/3292500.3330651},
doi = {10.1145/3292500.3330651},
booktitle = {Proceedings of the 25th ACM SIGKDD International Conference on Knowledge Discovery \& Data Mining},
pages = {2509–2517},
numpages = {9},
location = {Anchorage, AK, USA},
series = {KDD '19}
}

@inproceedings{airbnb,
author = {Grbovic, Mihajlo and Cheng, Haibin},
title = {Real-time Personalization using Embeddings for Search Ranking at {Airbnb}},
year = {2018},
isbn = {9781450355520},
publisher = {Association for Computing Machinery},
address = {New York, NY, USA},
url = {https://doi.org/10.1145/3219819.3219885},
doi = {10.1145/3219819.3219885},
booktitle = {Proceedings of the 24th ACM SIGKDD International Conference on Knowledge Discovery \& Data Mining},
pages = {311–320},
numpages = {10},
location = {London, United Kingdom},
series = {KDD '18}
}

@inproceedings{itemsage,
author = {Baltescu, Paul and Chen, Haoyu and Pancha, Nikil and Zhai, Andrew and Leskovec, Jure and Rosenberg, Charles},
title = {{ItemSage}: Learning Product Embeddings for Shopping Recommendations at {Pinterest}},
year = {2022},
isbn = {9781450393850},
publisher = {Association for Computing Machinery},
address = {New York, NY, USA},
url = {https://doi.org/10.1145/3534678.3539170},
doi = {10.1145/3534678.3539170},
booktitle = {Proceedings of the 28th ACM SIGKDD Conference on Knowledge Discovery and Data Mining},
pages = {2703–2711},
numpages = {9},
location = {Washington DC, USA},
series = {KDD '22}
}

@article{nsg,
author = {Fu, Cong and Xiang, Chao and Wang, Changxu and Cai, Deng},
title = {Fast approximate nearest neighbor search with the navigating spreading-out graph},
year = {2019},
publisher = {VLDB Endowment},
volume = {12},
number = {5},
issn = {2150-8097},
url = {https://doi.org/10.14778/3303753.3303754},
doi = {10.14778/3303753.3303754},
journal = {Proc. VLDB Endow.},
month = jan,
pages = {461–474},
numpages = {14}
}

@misc{bigann21,
      title={Results of the {NeurIPS}'21 Challenge on Billion-Scale Approximate Nearest Neighbor Search},
      author={Harsha Vardhan Simhadri and George Williams and Martin Aumüller and Matthijs Douze and Artem Babenko and Dmitry Baranchuk and Qi Chen and Lucas Hosseini and Ravishankar Krishnaswamy and Gopal Srinivasa and Suhas Jayaram Subramanya and Jingdong Wang},
      year={2022},
      howpublished={arXiv:2205.03763},
      primaryClass={cs.LG},
      url={https://arxiv.org/abs/2205.03763},
}

@article{manu,
author = {Guo, Rentong and Luan, Xiaofan and Xiang, Long and Yan, Xiao and Yi, Xiaomeng and Luo, Jigao and Cheng, Qianya and Xu, Weizhi and Luo, Jiarui and Liu, Frank and Cao, Zhenshan and Qiao, Yanliang and Wang, Ting and Tang, Bo and Xie, Charles},
title = {{Manu}: a cloud native vector database management system},
year = {2022},
publisher = {VLDB Endowment},
volume = {15},
number = {12},
issn = {2150-8097},
url = {https://doi.org/10.14778/3554821.3554843},
doi = {10.14778/3554821.3554843},
journal = {Proc. VLDB Endow.},
month = aug,
pages = {3548–3561},
numpages = {14}
}

@misc{ooddiskann,
      title={{OOD-DiskANN}: Efficient and Scalable Graph {ANNS} for Out-of-Distribution Queries},
      author={Shikhar Jaiswal and Ravishankar Krishnaswamy and Ankit Garg and Harsha Vardhan Simhadri and Sheshansh Agrawal},
      year={2022},
      howpublished={arXiv:2211.12850},
      primaryClass={cs.LG},
      url={https://arxiv.org/abs/2211.12850},
}

@misc{samsung-ddr5,
  author       = {{Samsung Semiconductor}},
  title        = {{DDR5} Data-centric {DRAM} Memory},
  howpublished = {\url{https://semiconductor.samsung.com/dram/ddr/ddr5/}},
  note         = {Accessed Dec. 2025}
}

@misc{samsung-pm9d3a,
  author       = {{Samsung Semiconductor}},
  title        = {{PCIe} {Gen5.0} {PM9D3A} Data-centric {NVMe} {SSD}},
  howpublished = {\url{https://semiconductor.samsung.com/ssd/datacenter-ssd/pm9d3a/}},
  note         = {Accessed Dec. 2025}
}

@misc{trendforce-1q26,
  author       = {{TrendForce}},
  title        = {Rapid Contract Price Surge Drives {1Q26} {DRAM} Industry Up 81\% {QoQ}},
  howpublished = {\url{https://www.trendforce.com/presscenter/news/20260601-13070.html}},
  month        = jun,
  year         = {2026}
}

@misc{trendforce-3q26,
  author       = {{TrendForce}},
  title        = {{AI} Server Demand Continues to Support Memory Prices in {3Q26}, but Gains Moderate},
  howpublished = {\url{https://www.trendforce.com/presscenter/news/20260703-13134.html}},
  month        = jul,
  year         = {2026}
}

@misc{phoronix-9754,
  author       = {Michael Larabel},
  title        = {{AMD} {EPYC} 9754 Benchmarks for the 128-Core {Bergamo} Review},
  howpublished = {Phoronix, \url{https://www.phoronix.com/review/amd-epyc-9754-bergamo}},
  month        = jun,
  year         = {2023}
}

@misc{supermicro-2025hs,
  author       = {{Wiredzone}},
  title        = {Supermicro {AS-2025HS-TNR} {Hyper} {2U} Barebone, Dual {AMD} {EPYC} 9004/9005},
  howpublished = {\url{https://www.wiredzone.com/shop/product/10025446-supermicro-as-2025hs-tnr-hyper-2u-barebone-dual-amd-epyc-9004-9005-series-processors-4th-5th-generation-10720}},
  note         = {Accessed Sep. 2026}
}

@misc{nvidia-cx7,
  author       = {{Cloud Ninjas}},
  title        = {{NVIDIA} {ConnectX-7} {EN} Adapter Card, 100{GbE}, Dual-Port {QSFP}, {PCIe} 5.0 x16},
  howpublished = {\url{https://cloudninjas.com/products/nvidia-connectx-7-en-adapter-card-100-gbe-dual-port-qsfp-pcie-5-0-x16-secure-boot-no-crypto}},
  note         = {Accessed Sep. 2026}
}
